\documentclass[12pt]{article}
\usepackage[english]{babel}
\usepackage[utf8]{inputenc}
\usepackage[T1]{fontenc}

\usepackage{amsbsy}
\usepackage{amsfonts}
\usepackage{amsmath}
\usepackage{amssymb}
\usepackage{amsthm}
\usepackage{mathtools}
\usepackage{dsfont}

\usepackage{graphicx} 
\usepackage[table]{xcolor}
\usepackage{multirow}
\usepackage{longtable}
\usepackage{booktabs}
\usepackage{float}
\usepackage{subcaption} % Fixes \begin{subfigure}

\usepackage{calc}
\usepackage{setspace}
\usepackage{fullpage}
\usepackage{indentfirst}
\usepackage{enumerate}

\usepackage{listings}
\usepackage{fancyvrb}
\usepackage{tcolorbox}
\usepackage{algorithm}     % Fixes \begin{algorithm}
	\usepackage{algpseudocode} % Fixes \begin{algorithmic}
		
\usepackage{natbib}
\usepackage{xr-hyper}
\usepackage{hyperref}
\usepackage{bookmark}
\usepackage{cleveref}

\hypersetup{
	colorlinks=true,
	linkcolor=red,
	citecolor=teal,
	filecolor=red,
	urlcolor=teal,
}
		
\newcommand{\blind}{1}

\newtheorem{theorem}{Theorem}[section]

\newtheorem{definition}{Definition}[section]

\begin{document}

\def\spacingset#1{\renewcommand{\baselinestretch}
	{#1}\small\normalsize} \spacingset{1}

\if1\blind
{
	\title{\bf  Discrete HAR models for persistent count time series
	}
	\author{Keerthi Venkatesh\footnote{E-mail: \textcolor{teal}{\texttt{keerthi.venkatesh@ucdconnect.ie}}},\,\, Luiza Piancastelli\footnote{E-mail: \textcolor{teal}{\texttt{luiza.piancastelli@ucd.ie}}}\,\,\, and\, Wagner Barreto-Souza\footnote{E-mail: \textcolor{teal}{\texttt{wagner.barreto-souza@ucd.ie}} (Corresponding Author)}\hspace{.2cm}\\
		{\it \normalsize School of Mathematics and Statistics, University College Dublin, Republic of Ireland}}
	\maketitle
} \fi
\if0\blind
{
	\bigskip
	\bigskip
	\bigskip
	\begin{center}
		{\LARGE\bf Discrete HAR models for persistent count time series}
	\end{center}
	\medskip
} \fi

\bigskip
\addtocontents{toc}{\protect\setcounter{tocdepth}{1}}

\begin{abstract}
This paper introduces discrete Heterogeneous AutoRegressive (dHAR) models designed to capture persistent dependencies in count time series inspired by the continuous HAR models by \cite{corsi2009simple}. The proposed observation-driven framework assumes a discrete conditional distribution given the past observations and incorporates short-term (daily), medium-term (weekly) and long-term (monthly) dependencies into the conditional mean using lag averages of past observations and conditional means. Stationarity and ergodicity of the dHAR models are established. Model parameters are estimated via conditional maximum likelihood, with finite-sample properties evaluated through Monte Carlo simulations alongside a comparison of Hessian-based and parametric bootstrap standard errors. Empirical applications to daily New York City COVID-19 mortality counts (public health) and Boeing trading intensity counts (finance) demonstrate that the dHAR model effectively captures multi-horizon temporal persistence across distinct fields.
\end{abstract}
			
\section{Introduction}

Long memory, also known as persistence or long-range dependence, is characterised by an autocorrelation function that decays according to a power law rather than exponentially. While this property is well-established for continuous-valued time series, with extensive applications in economics and finance \citep{granger1980introduction, hosking1981fractional, comte1998long, corsi2009simple}, its extension to count-valued processes poses distinct methodological challenges. This paper addresses the treatment and estimation of count time series exhibiting long memory. Applying continuous-based models to discrete count series (e.g., daily mortality, hospitalisations, or regional accident counts) introduces severe limitations, including low accuracy in small-count regimes, improper handling of zero occurrences, and the generation of incoherent forecasts.
			
To model count time series, observation-driven processes such as integer-valued autoregressive \citep{alzalo1987,mck1988} and integer-valued generalized autoregressive conditional heteroskedasticity \citep{ferland2006integer,foketal2009,zhu2011negative,silva2019flexible} models (respectively denoted as INAR and INGARCH) have been extensively developed. However, because these approaches inherently exhibit short-memory dynamics, they fail to capture the long-range dependence observed in many empirical persistent count series.
			
Recent literature has addressed this limitation through various long-memory extensions for count processes, including renewal processes \citep{cui2009new}, fractionally integrated INAR/INGARCH structures such as INARFIMA \citep{quoreshi2014long} and INFIGARCH/INHYGARCH \citep{segnon2019long}, multivariate models \citep{livsey2018multivariate}, random coefficient specifications \citep{beran2024strongly, beran2025random}, and Bayesian count models \citep{chakraborty2022bayesian,yan2025futures}. Other contributions on the area are due to \cite{lund2016long}, \cite{yu2023integer}, \cite{bisaglia2025forecasting} and \cite{xuetal2025}. Although methodological advancements  have addressed estimation and forecasting, fractional differencing operators and complex latent structures impose heavy computational costs and yield difficult parameter interpretations. Furthermore, hybrid formulations that adapt continuous long-memory architectures (e.g., FINARCH or HYGARCH) to discrete conditional means are often mathematically ill-defined, a limitation explicitly noted by \cite{beran2025random} regarding the specifications in \cite{quoreshi2014long} and \cite{segnon2019long}, which potentially extends to other existing models in this domain. In continuous time series, the heterogeneous autoregressive (HAR) framework \citep{corsi2009simple} circumvents these issues by parsimoniously approximating long memory via multi-horizon lag averages (e.g., daily, weekly, and monthly components). However, an observation-driven approach that integrates this HAR structure directly into discrete conditional distributions remains underdeveloped.

This paper addresses this limitation by introducing the discrete Heterogeneous AutoRegressive (dHAR) model for count time series. Inspired by the continuous HAR model by \cite{corsi2009simple}, and operating within an observation-driven framework under Poisson and negative binomial conditional distributions given past information, the proposed dHAR model formulates the conditional mean as a function of multi-horizon averages (such as daily, weekly, and monthly lags) of past observations and conditional means. We introduce two formulations: linear and log-linear specifications, with the latter motivated by ensuring non-negativity of the conditional mean, improving numerical stability during maximum likelihood estimation, and adding modelling flexibility. We establish theoretical conditions for stationarity and ergodicity of the dHAR processes, and evaluate finite-sample parameter estimation performance via Monte Carlo simulations alongside a comparison of Hessian-based and parametric bootstrap standard errors. Overall, the proposed model provides a simple, short-term formulation that successfully approximates long-memory behaviour in a tractable and parsimonious manner. To demonstrate the practical utility of the framework, we apply the dHAR specification across two distinct domains: daily New York City COVID-19 mortality counts in public health and Boeing trading intensity counts in finance. The empirical results show that the dHAR model effectively captures multi-horizon temporal persistence across both fields, avoids negative prediction bounds inherent to continuous HAR models, and delivers competitive performance against standard benchmark specifications.
			
The remainder of the paper is organized as follows. Section~\ref{sec:dHAR} introduces the linear and log-linear dHAR specifications along with stationarity and ergodicity conditions. Section~\ref{sec:inference} outlines conditional maximum likelihood estimation, score and Hessian derivations, parametric bootstrap procedures, and Monte Carlo simulations evaluating finite-sample estimator properties as well as bootstrap versus Hessian-based standard errors. Section~\ref{sec:applications} presents the empirical applications to New York City COVID-19 mortality counts and Boeing trading intensity counts. Section \ref{sec:conclusion} provides concluding remarks.

\section{The discrete Heterogeneous AutoRegressive models}\label{sec:dHAR}

We introduce a class of count time series models to handle persistence inspired by the heterogeneous autoregressive (HAR) model of \citet{corsi2009simple} for continuous realised volatility, which are defined by
\begin{equation}
\mbox{RV}_t = \beta_0 + \beta_d \mbox{RV}_{t-1} + \beta_w \mbox{RV}_{t-1}^{(w)} + \beta_m \mbox{RV}_{t-1}^{(m)} + \varepsilon_t,
\label{eq:corsi}
\end{equation}
where $\mbox{RV}_t$ denotes the realised volatility (response time series), $\{\varepsilon_t\}_{t \in \mathbb{Z}}$ is a sequence of zero-mean white noise errors with variance $\sigma_\varepsilon^2$, and $\mbox{RV}_{t-1}^{(w)} = \frac{1}{5}\sum_{i=1}^{5} \mbox{RV}_{t-i}$ and $\mbox{RV}_{t-1}^{(m)} = \frac{1}{22}\sum_{i=1}^{22} \mbox{RV}_{t-i}$ denote the weekly and monthly volatility components. 

We now introduce some notation to define our models. Let $\{X_t\}_{t \in \mathbb{Z}}$ be a count-valued time series and $\mathcal{F}_{t-1} = \sigma(X_{t-1}, X_{t-2}, \dots)$ be the $\sigma$-algebra generated by the history $X_{t-1}, X_{t-2}, \dots$. Along with this paper, conditional on $\mathcal{F}_{t-1}$, $X_t$ will be assumed to follow a discrete distribution, denoted by $D(\mu_t, \phi)$, which is parameterised by its conditional mean $\mu_t = \mathbb{E}(X_t \mid \mathcal{F}_{t-1})$ and dispersion parameter $\phi$:
\begin{equation*}
X_t \mid \mathcal{F}_{t-1} \sim D(\mu_t, \phi).
\end{equation*}
Throughout this paper, $D(\mu_t, \phi)$ denotes either a Poisson distribution ($\phi=1$), where $\text{Var}(X_t \mid \mathcal{F}_{t-1}) = \mu_t$, or a negative binomial distribution ($\phi > 0$), where conditional overdispersion is modelled via $\text{Var}(X_t \mid \mathcal{F}_{t-1}) = \mu_t + \mu_t^2 / \phi$.

To establish notation parallel to \eqref{eq:corsi}, we define weekly and monthly lag components for the observation process $\{X_t\}$ as
\begin{equation*}
X_{t-1}^{(w)} = \frac{1}{k-1}\sum_{i=2}^{k}X_{t-i} \quad \text{and} \quad X_{t-1}^{(m)} = \frac{1}{l-k}\sum_{i=k+1}^{l}X_{t-i},
\end{equation*}
where $1 < k < l$. In financial applications, setting $k = 5$ and $l = 22$ is standard to reflect working days in a month. Conversely, for complete daily data (including weekends), as in our COVID-19 mortality application, setting $k = 7$ and $l = 30$ is more appropriate. Similarly, the weekly and monthly components for the conditional mean process $\{\mu_t\}$ are defined as
\begin{equation*}
\mu_{t-1}^{(w)} = \frac{1}{k-1}\sum_{i=2}^{k}\mu_{t-i} \quad \text{and} \quad \mu_{t-1}^{(m)} = \frac{1}{l-k}\sum_{i=k+1}^{l}\mu_{t-i}.
\end{equation*}

We now define a linear discrete HAR process and establish its stationarity and ergodicity in what follows.

\begin{definition}[Linear discrete HAR process]
\label{def:linear_dhar}
The process $\{X_t\}_{t \in \mathbb{Z}}$ is said to be a linear discrete Heterogeneous AutoRegressive process, denoted by $\text{dHAR}$, if $X_t \mid \mathcal{F}_{t-1} \sim D(\mu_t, \phi)$ and the conditional mean $\mu_t$ satisfies
\begin{equation}
	\mu_t = \psi_0 + \psi_d X_{t-1} + \psi_w X_{t-1}^{(w)} + \psi_m X_{t-1}^{(m)} + \kappa_d \mu_{t-1} + \kappa_w \mu_{t-1}^{(w)} + \kappa_m \mu_{t-1}^{(m)},
	\label{eq:linear_dhar}
\end{equation}
where $\psi_0 > 0$, $\psi_d, \psi_w, \psi_m \ge 0$, and $\kappa_d, \kappa_w, \kappa_m \ge 0$.
\end{definition}

\begin{theorem}[Stationarity and ergodicity of linear dHAR]
\label{thm:stat_linear}
Let $\{X_t\}_{t \in \mathbb{Z}}$ be the linear $\text{dHAR}$ process given in Definition~\ref{def:linear_dhar}, with $X_t \mid \mathcal{F}_{t-1} \sim D(\mu_t, \phi)$ specifying either a Poisson or negative binomial conditional distribution with $\mu_t$ as defined in (\ref{eq:linear_dhar}). If
\begin{equation}
	0 < \psi_d + \psi_w + \psi_m + \kappa_d + \kappa_w + \kappa_m < 1,
	\label{eq:stat_cond_linear}
\end{equation}
then there exists a unique stationary and ergodic solution to $\{X_t\}_{t \in \mathbb{Z}}$.
\end{theorem}

\begin{proof}
Expanding the weekly and monthly component averages in \eqref{eq:linear_dhar}, the conditional mean process can be expressed as
\begin{equation*}
	\mu_t = \psi_0 + \sum_{i=1}^{l} a_i X_{t-i} + \sum_{j=1}^{l} b_j \mu_{t-j},
\end{equation*}
where the weights/parameters are specified as
\begin{equation*}
	a_i = \begin{cases}
		\psi_d, & i = 1, \\
		\dfrac{\psi_w}{k-1}, & 2 \le i \le k, \\
		\dfrac{\psi_m}{l-k}, & k+1 \le i \le l,
	\end{cases}
	\quad \text{and} \quad
	b_j = \begin{cases}
		\kappa_d, & j = 1, \\
		\dfrac{\kappa_w}{k-1}, & 2 \le j \le k, \\
		\dfrac{\kappa_m}{l-k}, & k+1 \le j \le l.
	\end{cases}
\end{equation*}
This demonstrates that the linear $\text{dHAR}$ model admits an equivalent higher-order linear $\text{INGARCH}(l, l)$ representation. For the Poisson case ($D(\mu_t, 1)$), the necessary and sufficient condition for strict stationarity and ergodicity with finite moments is $\sum_{i=1}^{l} (a_i + b_i) < 1$ \citep{ferland2006integer}. For the negative binomial case ($D(\mu_t, \phi)$ with $\phi > 0$), the same contraction condition $\sum_{i=1}^{l} (a_i + b_i) < 1$ ensures strict stationarity and ergodicity \citep{zhu2011negative,chrfok2014,silva2019flexible}. Summing the reparameterised coefficients gives $\sum_{i=1}^{l} a_i = \psi_d + \psi_w + \psi_m$ and $\sum_{i=1}^{l} b_i = \kappa_d + \kappa_w + \kappa_m$. Thus, condition \eqref{eq:stat_cond_linear} ensures strict stationarity and ergodicity under both Poisson and negative binomial specifications with finite moments.
\end{proof}

To eliminate parameter non-negativity restrictions during estimation and to make the models more flexible, for instance, accounting for possible negative autocorrelation \citep{fokianos2011loglinear}, we also introduce a log-linear specification. Let $\nu_t = \log(\mu_t)$ and $Z_t = \log(X_t + 1)$. The corresponding log-transformed weekly and monthly lag components are defined as
\begin{equation*}
Z_{t-1}^{(w)} = \frac{1}{k-1}\sum_{i=2}^{k}Z_{t-i} \quad \text{and} \quad Z_{t-1}^{(m)} = \frac{1}{l-k}\sum_{i=k+1}^{l}Z_{t-i},
\end{equation*}
and
\begin{equation*}
\nu_{t-1}^{(w)} = \frac{1}{k-1}\sum_{i=2}^{k}\nu_{t-i} \quad \text{and} \quad \nu_{t-1}^{(m)} = \frac{1}{l-k}\sum_{i=k+1}^{l}\nu_{t-i}.
\end{equation*}

\begin{definition}[Log-linear discrete HAR process]
\label{def:log_linear_dhar}
The process $\{X_t\}_{t \in \mathbb{Z}}$ is said to be a log-linear Discrete Heterogeneous AutoRegressive process, denoted by $\text{log-dHAR}$, if $X_t \mid \mathcal{F}_{t-1} \sim D(\mu_t, \phi)$ and the log-conditional mean $\nu_t = \log(\mu_t)$ satisfies
\begin{equation}
	\nu_t = \alpha_0 + \alpha_d Z_{t-1} + \alpha_w Z_{t-1}^{(w)} + \alpha_m Z_{t-1}^{(m)} + \pi_d \nu_{t-1} + \pi_w \nu_{t-1}^{(w)} + \pi_m \nu_{t-1}^{(m)},
	\label{eq:log_linear}
\end{equation}
where $\alpha_0, \alpha_d, \alpha_w, \alpha_m, \pi_d, \pi_w, \pi_m \in \mathbb{R}$.
\end{definition}

The exponential link $\mu_t = \exp(\nu_t)$ guarantees strict positivity of the conditional mean $\mu_t$ almost surely without requiring constrained parameter spaces. Next, the stationarity and ergodicity of the log-dHAR model is established.

\begin{theorem}[Stationarity and ergodicity of log-linear dHAR]
\label{thm:stat_log}
Let $\{X_t\}_{t \in \mathbb{Z}}$ be the log-linear dHAR process given in Definition \ref{def:log_linear_dhar}, with $X_t \mid \mathcal{F}_{t-1} \sim \mathcal{D}(\mu_t, \phi)$ specifying either a Poisson or negative binomial conditional distribution, with  the log-conditional mean $\nu_t = \log(\mu_t)$ satisfiying (\ref{eq:log_linear}).
If 
\begin{equation}
	\max(|\pi_d|, |\alpha_d + \pi_d|) + \max(|\pi_w|, |\alpha_w + \pi_w|) + \max(|\pi_m|, |\alpha_m + \pi_m|) < 1,
\end{equation}
then there exists a unique stationary and ergodic solution to $\{X_t\}_{t \in \mathbb{Z}}$.
\end{theorem}

\begin{proof}
Expanding the log-transformed component averages $Z_{t-1}^{(w)} = \dfrac{1}{k-1} \displaystyle\sum_{i=2}^k Z_{t-i}$, $Z_{t-1}^{(m)} = \dfrac{1}{l-k} \displaystyle\sum_{i=k+1}^l Z_{t-i}$, $\nu_{t-1}^{(w)} = \dfrac{1}{k-1} \displaystyle\sum_{i=2}^k \nu_{t-i}$, and $\nu_{t-1}^{(m)} = \dfrac{1}{l-k} \displaystyle\sum_{i=k+1}^l \nu_{t-i}$, the log-conditional mean (\ref{eq:log_linear}) can be expressed in general $l$-th order log-linear observation-driven form:
\begin{equation*}
	\nu_t = \alpha_0 + \sum_{i=1}^l c_i Z_{t-i} + \sum_{j=1}^l d_j \nu_{t-j},
\end{equation*}
where the parameter weights $c_i$ and $d_j$ are defined as:
\begin{equation*}
	c_i = \begin{cases} 
		\alpha_d, & i = 1, \\ 
		\dfrac{\alpha_w}{k-1}, & 2 \le i \le k, \\ 
		\dfrac{\alpha_m}{l-k}, & k + 1 \le i \le l 
	\end{cases}
	\qquad \text{and} \qquad
	d_j = \begin{cases} 
		\pi_d, & j = 1, \\ 
		\dfrac{\pi_w}{k-1}, & 2 \le j \le k, \\ 
		\dfrac{\pi_m}{l-k}, & k + 1 \le j \le l. 
	\end{cases}
\end{equation*}
Following \cite{fokianos2011loglinear} and \cite{liboschik2017tscount}, and the general framework established by \cite{simetal2021}, a sufficient condition to obtain stability and ergodicity of a log-linear model is given by
\begin{equation*}\label{ineq:loglin}
	\sum_{i=1}^l \max(|d_i|, |c_i + d_i|) < 1.
\end{equation*}
Decomposing this summation across the daily, weekly, and monthly lag horizons yields:
\begin{align*}
	\sum_{i=1}^l \max(|d_i|, |c_i + d_i|) 
	= \max(|d_1|, |c_1 + d_1|) + \sum_{i=2}^k \max(|d_i|, |c_i + d_i|) + \sum_{i=k+1}^l \max(|d_i|, |c_i + d_i|) \\
	= \max(|\pi_d|, |\alpha_d + \pi_d|) + \sum_{i=2}^k \frac{1}{k-1} \max(|\pi_w|, |\alpha_w + \pi_w|) + \sum_{i=k+1}^l \frac{1}{l-k} \max(|\pi_m|, |\alpha_m + \pi_m|) \\
	= \max(|\pi_d|, |\alpha_d + \pi_d|) + \max(|\pi_w|, |\alpha_w + \pi_w|) + \max(|\pi_m|, |\alpha_m + \pi_m|)<1,
\end{align*}
which gives the desirable sufficient condition to ensure the existence and uniqueness of a stationary and ergodic solution to $\{X_t\}_{t \in \mathbb{Z}}$ according to \cite{simetal2021}.
\end{proof}

\begin{figure}[ht!]
\centering
\includegraphics[width=1.0\textwidth]{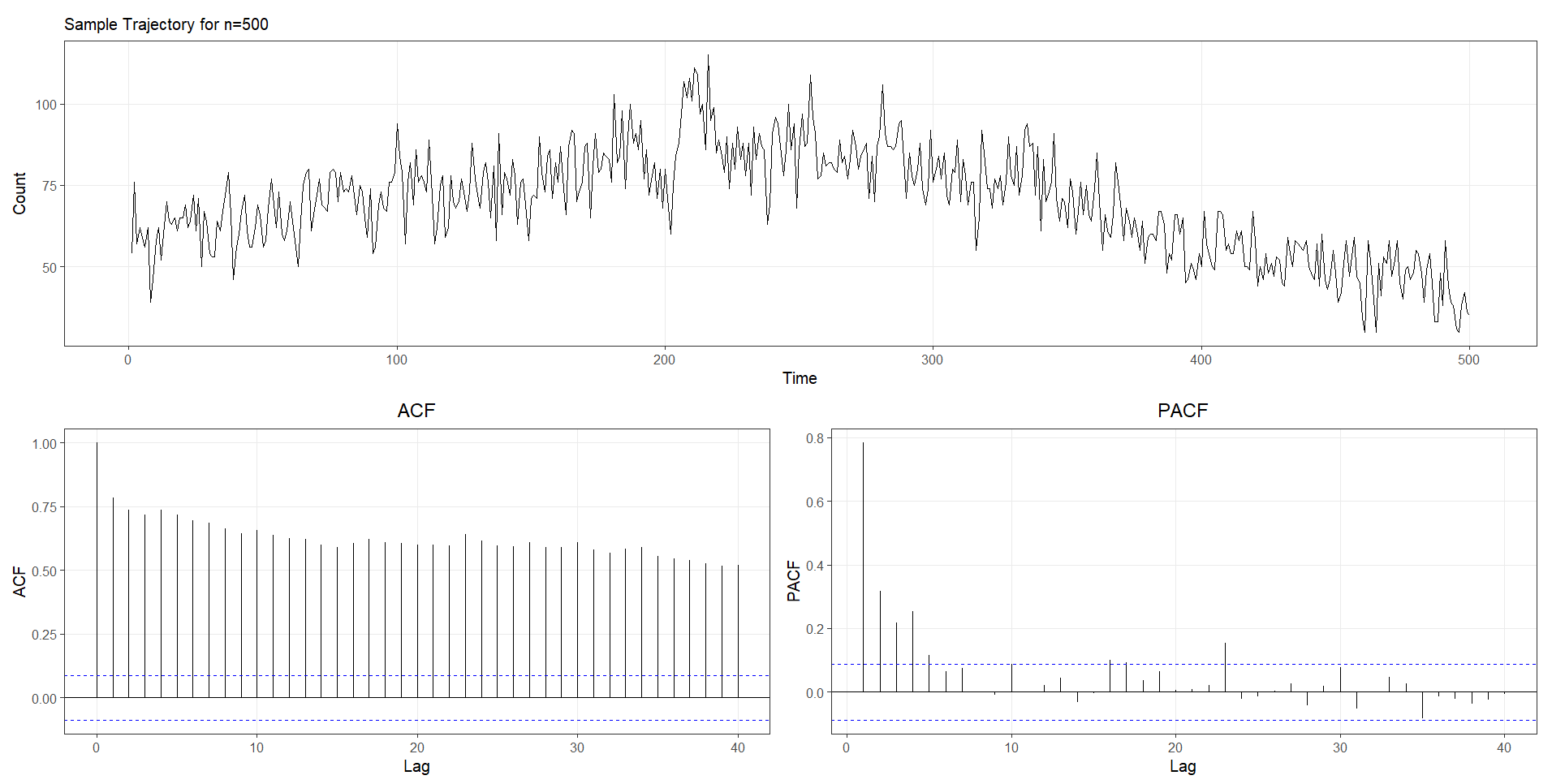}
\caption{Simulated trajectory, sample ACF, and sample PACF from a linear Poisson dHAR model.}
\label{fig:poisson_trajectory}
\end{figure}

\begin{figure}[ht!]
\centering
\includegraphics[width=1.0\textwidth]{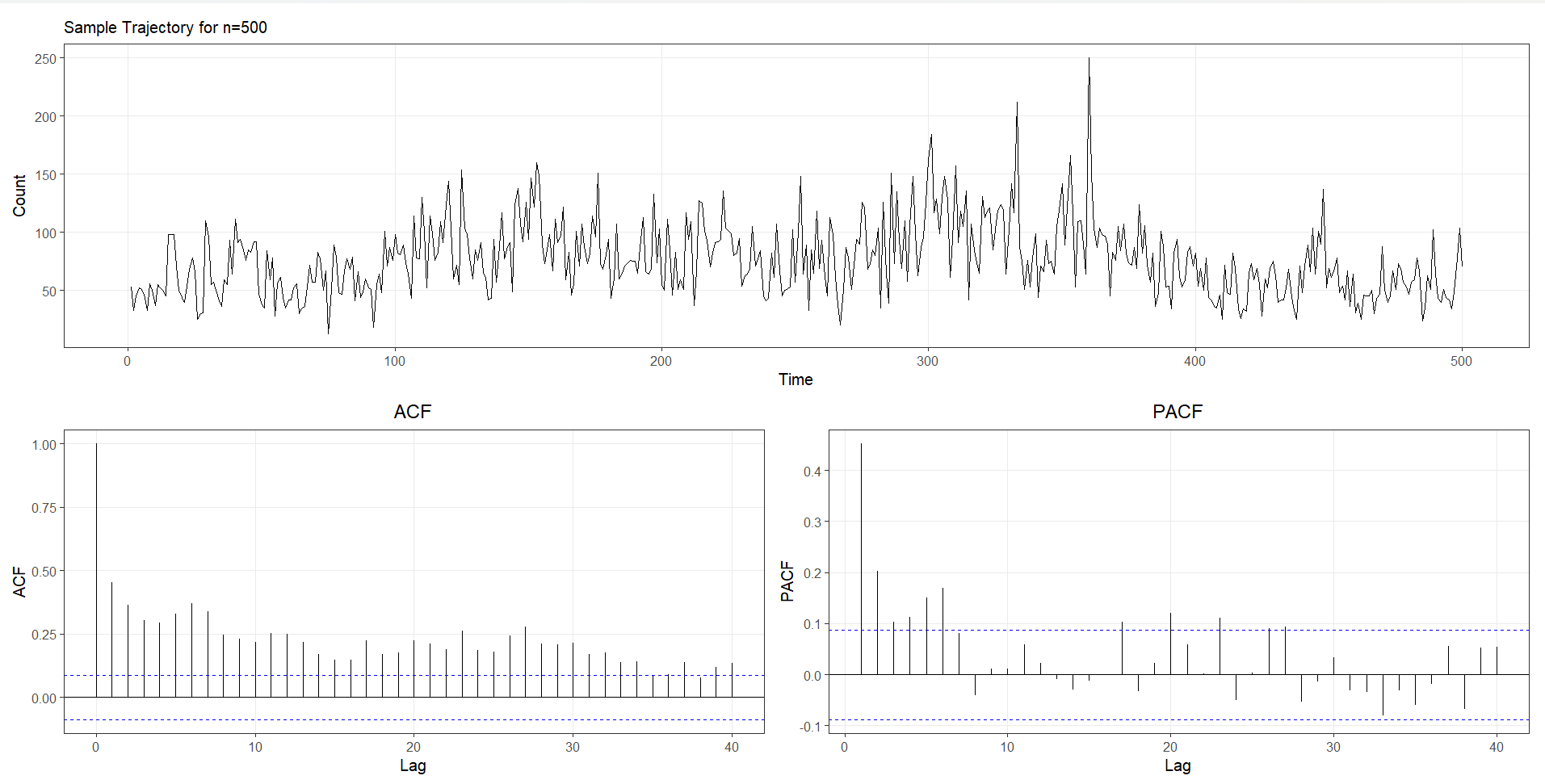}
\caption{Simulated trajectory, sample ACF, and sample PACF from a linear negative binomial dHAR model.}
\label{fig:negative_binomial_trajectory}
\end{figure}

To illustrate the dynamic properties of the proposed models, we generate simulated trajectories of length $n = 500$ for the linear dHAR specifications. The parameter values are set to $\psi_0 = 1.5$, $\psi_d = 0.3$, $\psi_w = 0.2$, $\psi_m = 0.1$, $\kappa_d = 0.15$, $\kappa_w = 0.05$, and $\kappa_m = 0.03$. Figure~\ref{fig:poisson_trajectory} displays a simulated path alongside its sample autocorrelation function (ACF) and partial autocorrelation function (PACF) for the linear Poisson dHAR model. The trajectory exhibits pronounced activity clustering, characterized by persistent periods of elevated and muted count intensity. The sample ACF decays slowly across lags, whereas the PACF is dominated by a primary spike at lag 1 with minor decaying dependencies at higher lags. Figure~\ref{fig:negative_binomial_trajectory} presents the corresponding simulated trajectory and autocorrelation structures for the linear negative binomial dHAR model with $\phi=10$. This path reflects higher conditional variance stemming from the additional overdispersion governed by the parameter $\phi$. The ACF demonstrates persistent positive autocorrelation with slow decay, illustrating long-memory behaviour, while the PACF values beyond lag 1 remain predominantly within statistical significance bounds. Overall, these trajectories demonstrate that discrete dHAR models effectively mimic the long-range dependence characteristic for discrete time series in a similar fashion that traditional HAR frameworks by \cite{corsi2009simple} do for continuous time series.

We emphasise that dHAR processes are formally short-memory models, yet in practice they closely approximate persistence, analogously to the HAR model of \cite{corsi2009simple} in the continuous case. Next, we turn to parameter estimation and the computation of standard errors.

\section{Estimation of parameters}\label{sec:inference}

Parameter estimation for the discrete Heterogeneous AutoRegressive models is conducted via conditional maximum likelihood estimation (CMLE). Let $\boldsymbol{X} = (X_1, \dots, X_n)^\top$ be an observed count time series, and let $m = \max(k, l)$ denote the maximum lag length. Conditioning on the initial observations $\{X_1, \dots, X_m\}$ and initial conditional means $\{\mu_1, \dots, \mu_m\}$, the conditional log-likelihood function is
\begin{equation*}
\ell(\boldsymbol{\theta}) = \sum_{t=m+1}^{n} \ell_t(\boldsymbol{\theta}),
\end{equation*}
where $\ell_t(\boldsymbol{\theta}) = \log P(X_t = x_t \mid \mathcal{F}_{t-1}; \boldsymbol{\theta})$ denotes the log-likelihood contribution at time $t$.

For the Poisson specification ($X_t \mid \mathcal{F}_{t-1} \sim \text{Poisson}(\mu_t)$), the parameter vector is $\boldsymbol{\theta} = (\psi_0, \psi_d, \psi_w, \psi_m, \kappa_d, \kappa_w, \kappa_m)^\top$, and the conditional log-likelihood contribution simplifies to
\begin{equation*}
\ell_t(\boldsymbol{\theta}) = X_t \log(\mu_t) - \mu_t - \log(X_t!).
\end{equation*}
For the negative binomial process ($X_t \mid \mathcal{F}_{t-1} \sim \text{NB}(\mu_t, \phi)$) with dispersion parameter $\phi > 0$, the extended parameter vector is $\boldsymbol{\theta} = (\psi_0, \psi_d, \psi_w, \psi_m, \kappa_d, \kappa_w, \kappa_m, \phi)^\top$. The conditional log-likelihood term at time $t$ is given by
\begin{equation*}
\ell_t(\boldsymbol{\theta}) = \log \Gamma(X_t + \phi^{-1}) - \log \Gamma(X_t + 1) - \log \Gamma(\phi^{-1}) + \phi^{-1} \log\left(\frac{\phi^{-1}}{\mu_t + \phi^{-1}}\right) + X_t \log\left(\frac{\mu_t}{\mu_t + \phi^{-1}}\right),
\end{equation*}
where $\Gamma(\cdot)$ is the gamma function. The conditional maximum likelihood estimator $\widehat{\boldsymbol{\theta}}$ is obtained by maximising $\ell(\boldsymbol{\theta})$ over the parameter space subject to parameter bounds ensuring stationarity; see the theoretical results provided in Section \ref{sec:dHAR}. The computation of the conditional score vector $\mathbf{U}(\boldsymbol{\theta}) = \sum_{t=m+1}^n \partial \ell_t(\boldsymbol{\theta})/\partial \boldsymbol{\theta}$ relies on the derivative vector $\mathbf{d}_t(\boldsymbol{\theta}) \equiv \partial \mu_t/\partial \boldsymbol{\theta} \in \mathbb{R}^7$. Recalling the Corsi-inspired component definitions
\begin{equation*}
X_{t-1}^{(w)} = \frac{1}{k-1}\sum_{i=2}^{k}X_{t-i}, \quad X_{t-1}^{(m)} = \frac{1}{l-k}\sum_{i=k+1}^{l}X_{t-i},
\end{equation*}
and
\begin{equation*}
\mu_{t-1}^{(w)} = \frac{1}{k-1}\sum_{i=2}^{k}\mu_{t-i}, \quad \mu_{t-1}^{(m)} = \frac{1}{l-k}\sum_{i=k+1}^{l}\mu_{t-i},
\end{equation*}
we define the aggregated derivative vectors $\mathbf{d}_{t-1}^{(w)}(\boldsymbol{\theta}) = \dfrac{1}{k-1}\displaystyle\sum_{i=2}^k \mathbf{d}_{t-i}(\boldsymbol{\theta})$ and $\mathbf{d}_{t-1}^{(m)}(\boldsymbol{\theta}) = \dfrac{1}{l-k}\displaystyle\sum_{i=k+1}^l \mathbf{d}_{t-i}(\boldsymbol{\theta})$. Differentiating the conditional mean equation recursively yields
\begin{equation*}
\mathbf{d}_t(\boldsymbol{\theta}) = \mathbf{w}_{t-1} + \kappa_d \mathbf{d}_{t-1}(\boldsymbol{\theta}) + \kappa_w \mathbf{d}_{t-1}^{(w)}(\boldsymbol{\theta}) + \kappa_m \mathbf{d}_{t-1}^{(m)}(\boldsymbol{\theta}), \quad t > m,
\end{equation*}
where $\mathbf{w}_{t-1} = \left(1, X_{t-1}, X_{t-1}^{(w)}, X_{t-1}^{(m)}, \mu_{t-1}, \mu_{t-1}^{(w)}, \mu_{t-1}^{(m)}\right)^\top$.

The score function for the Poisson model is
\begin{equation*}
\mathbf{U}(\boldsymbol{\theta}) = \sum_{t=m+1}^{n} \left(\frac{X_t - \mu_t}{\mu_t}\right) \mathbf{d}_t(\boldsymbol{\theta}).
\end{equation*}

For the negative binomial model, the score function assumes the form
\begin{align*}
\mathbf{U}(\boldsymbol{\theta}) =\sum_{t=m+1}^{n}
\begin{pmatrix}
	\dfrac{X_t - \mu_t}{\mu_t(1 + \phi \mu_t)} \mathbf{d}_t(\boldsymbol{\theta}) \\[12pt]
	\phi^{-2} \left[ \Psi(X_t + \phi^{-1}) - \Psi(\phi^{-1}) + \log\left(\dfrac{\phi^{-1}}{\mu_t + \phi^{-1}}\right) + \dfrac{\phi(X_t - \mu_t)}{1 + \phi \mu_t} \right]
\end{pmatrix},
\end{align*}
where $\Psi(\cdot) = \frac{d}{dx} \log \Gamma(\cdot)$ is the digamma function.

Let $\boldsymbol\theta_0$ denote the true value of $\boldsymbol\theta$. Under standard regularity conditions, the CMLE $\widehat{\boldsymbol{\theta}}$ satisfies the asymptotic normality $$\sqrt{n - m} \left( \widehat{\boldsymbol{\theta}} - \boldsymbol{\theta}_0 \right) \xrightarrow{d} N\left(\mathbf{0}, \mathbf{J}(\boldsymbol{\theta}_0)^{-1}\right),$$ as $n \to \infty$, where $\mathbf{J}(\boldsymbol{\theta}_0) = \operatorname{plim}_{n \to \infty} \dfrac{1}{n-m} \mathbb{E}\left[ -\displaystyle\sum_{t=m+1}^n \dfrac{\partial^2 \ell_t(\boldsymbol{\theta}_0)}{\partial \boldsymbol{\theta} \partial \boldsymbol{\theta}^\top} \right]$ is the conditional information matrix, with $\operatorname{plim}$ denoting the limit in probability. Formal asymptotic theory can be derived by adapting techniques established for INGARCH models, which we leave for future work.  Standard errors for the parameter estimates can be obtained from the inverse of the negative Hessian matrix evaluated at $\widehat{\boldsymbol{\theta}}$:
\[
\widehat{\mathbf{H}}(\widehat{\boldsymbol{\theta}}) = -\sum_{t=m+1}^{n} \frac{\partial^2 \ell_t(\widehat{\boldsymbol{\theta}})}{\partial \boldsymbol{\theta} \partial \boldsymbol{\theta}^\top},
\]
with estimated standard errors given by the square roots of the diagonal entries of $\widehat{\mathbf{H}}(\widehat{\boldsymbol{\theta}})^{-1}$.

Because Hessian-based standard errors rely on large-sample approximations and can be sensitive to boundary effects or finite-sample variability, we also consider a simulation-based alternative. Specifically, to assess finite-sample properties and compute robust standard errors, a parametric bootstrap scheme is provided and summarised in Algorithm~\ref{alg:parametric_bootstrap}, with a simulation-based comparison between the two approaches presented at the end of this section.

\begin{algorithm}[ht!]
\caption{Parametric Bootstrap Scheme for dHAR Models}
\label{alg:parametric_bootstrap}
\begin{algorithmic}[1]
	\Require Sample $\{X_t\}_{t=1}^n$, lag parameters $k, l$, bootstrap replications $B$.
	\State Compute CMLE $\widehat{\boldsymbol{\theta}}$ from $\{X_t\}_{t=1}^n$.
	\For{$b = 1, \dots, B$}
	\State Set $\mu_{t}^{(b)} = \widehat{\mu}_t$ and $X_t^{(b)} = X_t$ for $t = 1, \dots, m$.
	\For{$t = m+1, \dots, n$}
	\State Compute components $X_{t-1}^{(w, b)}, X_{t-1}^{(m, b)}$ and $\mu_{t-1}^{(w, b)}, \mu_{t-1}^{(m, b)}$.
	\State Calculate $\mu_t^{(b)} = \widehat{\psi}_0 + \widehat{\psi}_d X_{t-1}^{(b)} + \widehat{\psi}_w X_{t-1}^{(w, b)} + \widehat{\psi}_m X_{t-1}^{(m, b)} + \widehat{\kappa}_d \mu_{t-1}^{(b)} + \widehat{\kappa}_w \mu_{t-1}^{(w, b)} + \widehat{\kappa}_m \mu_{t-1}^{(m, b)}$.
	\State Generate $X_t^{(b)} \sim D\left(\mu_t^{(b)}, \widehat{\phi}\right)$.
	\EndFor
	\State Estimate $\widehat{\boldsymbol{\theta}}^{(b)}$ from the generated sample $\{X_t^{(b)}\}_{t=1}^n$.
	\EndFor
	\State Compute standard errors $\text{SE}_{\text{boot}}(\widehat{\theta}_i) = \sqrt{\frac{1}{B-1} \sum_{b=1}^B \left(\widehat{\theta}_i^{(b)} - \bar{\widehat{\theta}}_i\right)^2}$, where $\bar{\widehat{\theta}}_i = \frac{1}{B}\sum_{b=1}^B \widehat{\theta}_i^{(b)}$.
	\Return Bootstrap standard errors $\text{SE}_{\text{boot}}$.
\end{algorithmic}
\end{algorithm}

We now evaluate the finite-sample performance of the conditional maximum likelihood (CML) estimators for the discrete HAR model through a small Monte Carlo simulation. The simulation study uses weekly lag $k = 7$ and monthly lag $l = 30$, $M = 1000$ Monte Carlo replications, and sample sizes $n \in \{500, 1000, 2000\}$. We generate data from a Poisson dHAR model without feedback ($\kappa_d = \kappa_w = \kappa_m = 0$) and parameter vector $\theta = (\psi_0, \psi_d, \psi_w, \psi_m)^\top=(1,0.15,0.35,0.20)^\top$. Estimator accuracy and variability are assessed via the mean estimate, bias, root mean squared error (RMSE), and standard error (SE).

\begin{figure}[h]
	\centering
	\includegraphics[width=\linewidth,height=0.42\textheight,keepaspectratio]{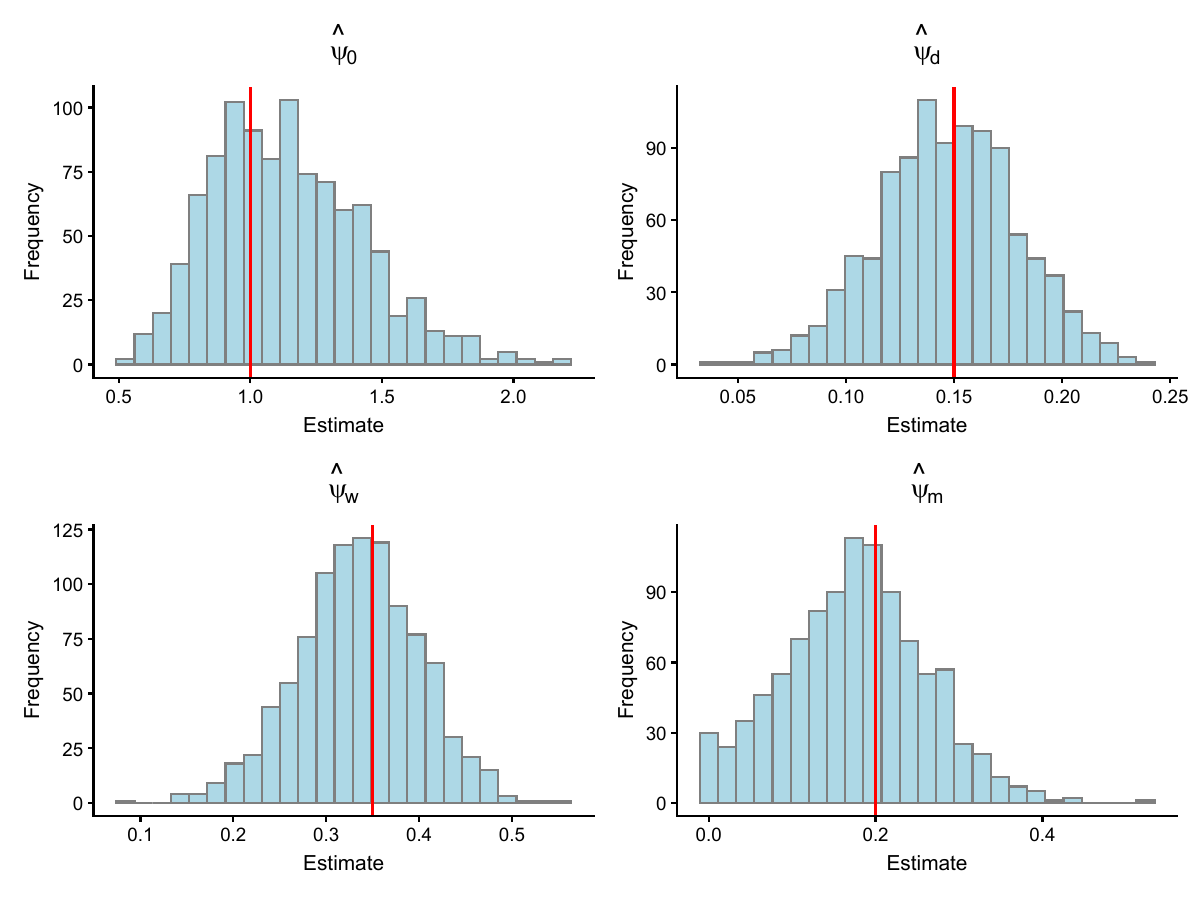}
	\caption{Sampling distributions for the Poisson dHAR model without feedback terms ($n = 1000$).}
	\label{fig:plot3}
\end{figure}

Table~\ref{tab:1} reports the mean estimate, bias, RMSE, and SE across different sample sizes $n \in \{500, 1000, 2000\}$ for the Poisson dHAR model described above, while Figure~\ref{fig:plot3} displays the corresponding sampling distribution histograms for $n = 1000$ relative to the true parameter values. Estimation precision improves systematically as the sample size increases across every parameter: bias, RMSE, and SE decrease as $n$ grows from $500$ to $2000$, and the empirical distributions in the histograms become tighter, more symmetric, and closer to normality around the true parameter values.

Because $\psi_0$ is a baseline intercept measured on the count-mean scale whereas $\psi_d$, $\psi_w$, and $\psi_m$ govern daily, weekly, and monthly persistence weights on different scales, raw bias and RMSE magnitudes are not directly comparable across parameters. Evaluated parameter by parameter, each estimator converges steadily toward its true value as $n$ increases; for instance, $\widehat{\psi}_0$ moves from a mean of $1.2668$ (bias $0.2668$, RMSE $0.4875$) at $n = 500$ to $1.0619$ (bias $0.0619$, RMSE $0.1985$) at $n = 2000$, while the persistence weights $\widehat{\psi}_d$, $\widehat{\psi}_w$, and $\widehat{\psi}_m$ also show consistent reductions in bias, RMSE, and SE across sample sizes. Overall, CML reliably recovers the true parameters across the tested settings, with larger sample sizes noticeably improving precision, particularly for the intercept. Simulations for the negative binomial case have been carried out, but are not reported here to save space; the conclusions are qualitatively similar to those for the Poisson case.

\begin{table}[h]
	\centering
	\begin{tabular}{llrrr}
		\toprule
		Parameter & Statistic & $n=500$ & $n=1000$ & $n=2000$ \\
		\midrule
		$\psi_0 = 1.00$ & Mean ($\widehat{\psi}_0$) & 1.2668 & 1.1418 & 1.0619 \\
		& Bias & 0.2668 & 0.1418 & 0.0619 \\
		& RMSE & 0.4875 & 0.3208 & 0.1985 \\
		& SE & 0.4289 & 0.2789 & 0.1881 \\
		\midrule
		$\psi_d = 0.15$ & Mean ($\widehat{\psi}_d$) & 0.1423 & 0.1471 & 0.1474 \\
		& Bias & $-$0.0077 & $-$0.0029 & $-$0.0026 \\
		& RMSE & 0.0469 & 0.0324 & 0.0226 \\
		& SE & 0.0469 & 0.0326 & 0.0229 \\
		\midrule
		$\psi_w = 0.35$ & Mean ($\widehat{\psi}_w$) & 0.3204 & 0.3341 & 0.3460 \\
		& Bias & $-$0.0296 & $-$0.0159 & $-$0.0040 \\
		& RMSE & 0.0965 & 0.0674 & 0.0448 \\
		& SE & 0.0910 & 0.0626 & 0.0438 \\
		\midrule
		$\psi_m = 0.20$ & Mean ($\widehat{\psi}_m$) & 0.1555 & 0.1750 & 0.1871 \\
		& Bias & $-$0.0445 & $-$0.0250 & $-$0.0129 \\
		& RMSE & 0.1231 & 0.0884 & 0.0595 \\
		& SE & 0.1279 & 0.0855 & 0.0586 \\
		\bottomrule
	\end{tabular}
	\caption{Simulation results for the Poisson dHAR model without feedback terms and $\boldsymbol\theta = (\psi_0, \psi_d, \psi_w, \psi_m)^\top=(1.0, 0.15, 0.35, 0.2)^\top$ ($1000$ replications).}\label{tab:1}
\end{table}

\begin{figure}[h]
	\centering
	\includegraphics[width=\textwidth]{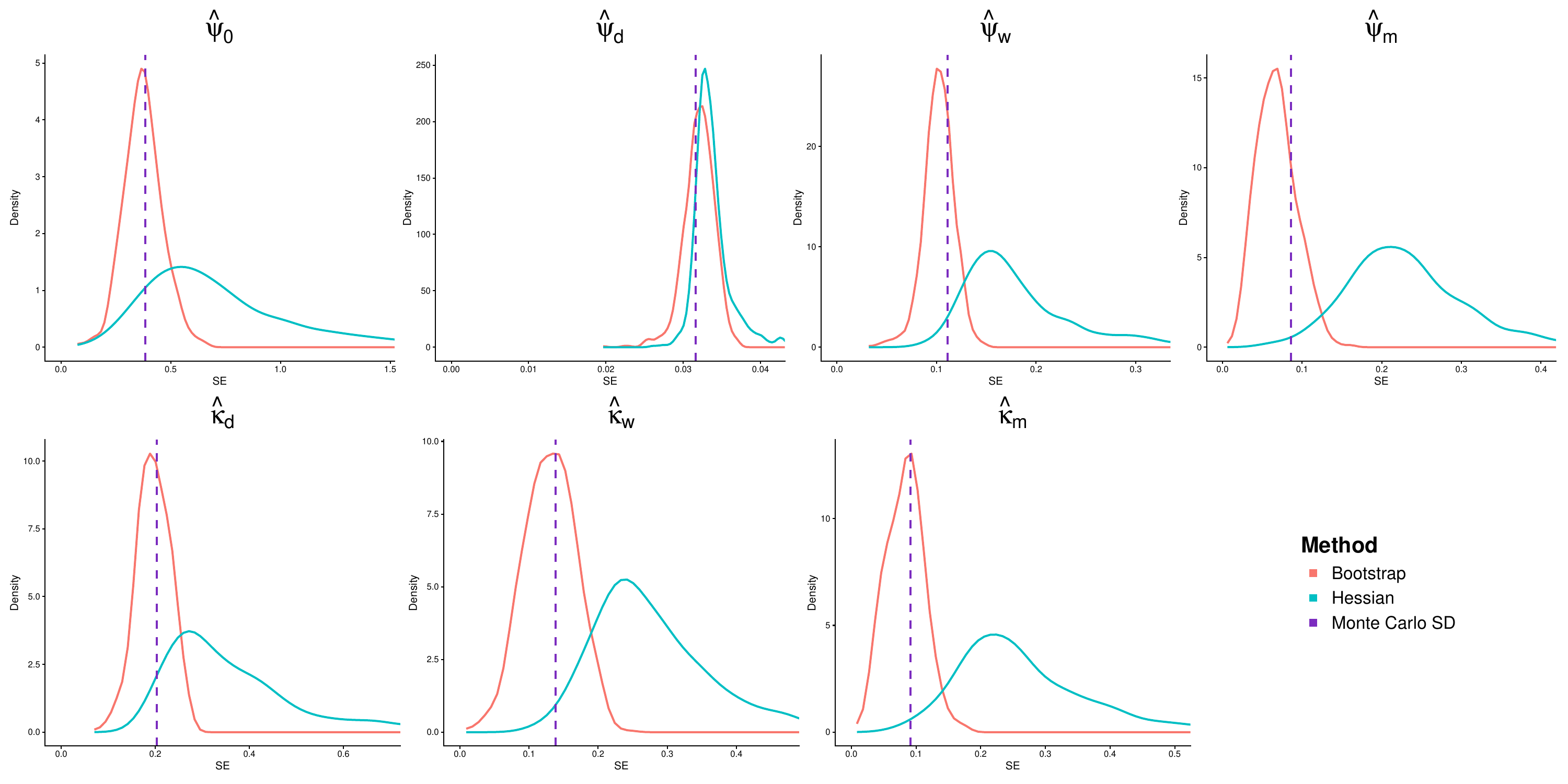}
	\caption{Comparison of Hessian-based and parametric bootstrap standard errors across Monte Carlo replications via estimated densities of standard errors (solid curves). Dashed vertical lines mark the empirical Monte Carlo standard deviations.}
	\label{fig:se-comparison}
\end{figure}

To evaluate standard error accuracy in finite samples, Figure~\ref{fig:se-comparison} reports results from a bootstrap experiment using weekly and monthly lags $k = 7$ and $l = 30$, and the setting $\boldsymbol\theta =(\psi_0,\psi_d,\psi_w,\psi_m,\kappa_d,\kappa_w,\kappa_m)^\top=(1.0, 0.15, 0.35, 0.2, 0.05, 0.002, 0.001)^\top$ for the linear Poisson dHAR model. We simulate $1000$ Monte Carlo samples of effective length $n = 1000$ and draw $B = 200$ parametric bootstrap replications per sample. Across most parameters, the parametric bootstrap standard errors align more closely with the empirical Monte Carlo standard deviations than do the Hessian-based standard errors, with the two approaches agreeing closely for the daily autoregressive parameter $\psi_d$.

Accordingly, we recommend parametric bootstrap standard errors when sample sizes are small or moderate, and Hessian-based standard errors when the sample size is large and asymptotic approximations are more accurate.

\section{Empirical illustrations}\label{sec:applications}

We evaluate the empirical performance of the proposed discrete HAR (dHAR) framework across two distinct persistent count datasets: daily COVID-19 mortality counts in New York City and scaled daily trading intensity counts for Boeing, Inc. (BA). Together, these applications illustrate how dHAR captures multi-horizon persistence across both public health and financial time series while preserving the discrete nature of the data.

\subsection{New York City COVID-19 mortality}

\begin{figure}[ht!]
	\centering
	\includegraphics[width=\linewidth,height=0.42\textheight,keepaspectratio]{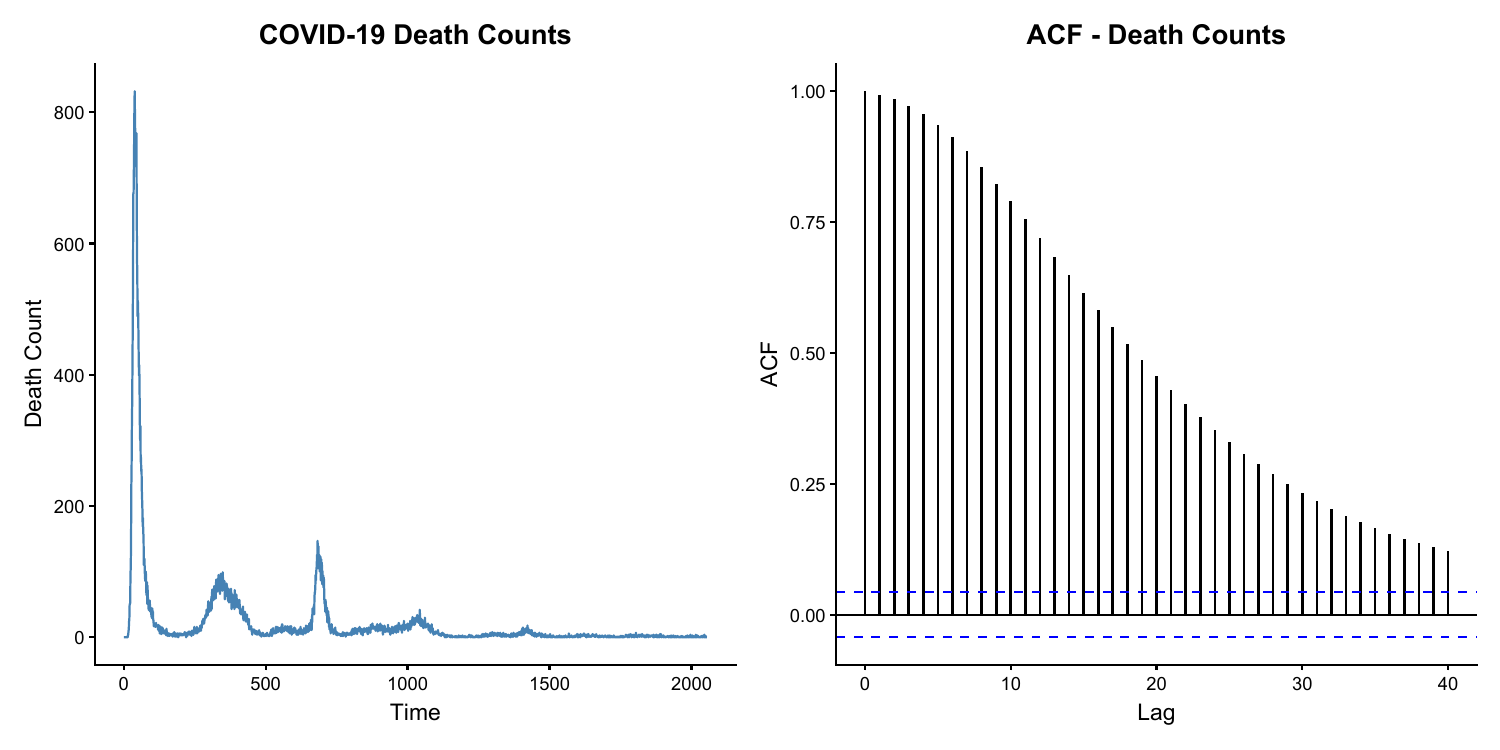}
	\caption{Daily New York City COVID-19 death counts and sample ACF.}
	\label{fig:plot6}
\end{figure}

We first analyse daily COVID-19 death counts from New York City's official public health surveillance system, aggregated by patient admission date from February 29, 2020 (the date of the first laboratory-confirmed case) to October 13, 2025, totalling 2054 observations. Because the time series is recorded daily across calendar days, we set the weekly and monthly lag horizons to $k = 7$ and $l = 30$. Figure~\ref{fig:plot6} displays the time series of daily New York City COVID-19 death counts (left) alongside its sample autocorrelation function (ACF) up to lag~40 (right). The count time series exhibits pronounced outbreak waves and volatility clustering, while the sample ACF decays slowly, indicating strong temporal persistence, and remains positive for all lags.

The observed daily death counts display substantial overdispersion, with a sample mean of $22.95$ and a sample variance of $5{,}660.74$. We also explored linear dHAR specifications for this series, but several estimates fell close to the boundary of the parameter space under non-negativity constraints, motivating the log-linear formulation to relieve these constraints and improve numerical stability.

Table~\ref{tab:combined_results} reports the conditional maximum likelihood estimates and standard errors for the log-linear Poisson and negative binomial dHAR specifications. Both models highlight strong multi-horizon persistence, with positive and highly significant short- and medium-term HAR effects ($\widehat{\alpha}_d$ and $\widehat{\alpha}_w$) across both specifications, while the monthly HAR component ($\widehat{\alpha}_m$) is statistically significant and negative in both the Poisson ($-0.169$, $\text{S.E.} = 0.011$) and negative binomial ($-0.060$, $\text{S.E.} = 0.024$) models. This negative monthly weight points to a longer-horizon dampening or corrective adjustment following sustained multi-week outbreak waves, tempering indefinite exponential growth on the log scale.

The feedback components differ across the two specifications: in the negative binomial model, the weekly feedback parameter ($\widehat{\kappa}_w = -0.188$, $\text{S.E.} = 0.050$) is statistically significant and negative, whereas $\widehat{\kappa}_d$ and $\widehat{\kappa}_m$ are statistically indistinguishable from zero at conventional levels; in the Poisson model, $\widehat{\kappa}_d$ and $\widehat{\kappa}_w$ vanish while the monthly feedback term ($\widehat{\kappa}_m = 0.026$, $\text{S.E.} = 0.012$) is marginally significant.

\begin{table}[ht!]
	\centering
	\small
	\begin{tabular}{lcccc}
		\toprule
		& \multicolumn{4}{c}{\textbf{Log-Linear Models}} \\
		\cmidrule(lr){2-5}
		& \multicolumn{2}{c}{\textbf{Poisson}}
		& \multicolumn{2}{c}{\textbf{NegBin}} \\
		\cmidrule(lr){2-3} \cmidrule(lr){4-5}
		\textbf{Parameter}
		& Est. & S.E. & Est. & S.E. \\
		\midrule
		$\alpha_0$ & $-$0.028 & 0.014  & $-$0.183 & 0.030 \\
		$\alpha_d$ & 0.4323 & 0.023  & 0.333  & 0.025 \\
		$\alpha_w$ & 0.605  & 0.050  & 0.818  & 0.113 \\
		$\alpha_m$ & $-$0.169 & 0.011  & $-$0.060 & 0.024 \\
		$\kappa_d$ & 0.000  & 0.033  & 0.126  & 0.081 \\
		$\kappa_w$ & 0.000  & 0.023  & $-$0.188 & 0.050 \\
		$\kappa_m$ & 0.026  & 0.012 & $-$0.001 & 0.026 \\
		$\phi$     & --     & --     & 54.662 & 7.985 \\
		\bottomrule
	\end{tabular}
	\caption{Conditional maximum likelihood estimates and standard errors for the log-linear Poisson and negative binomial dHAR specifications on NYC COVID-19 death counts.}\label{tab:combined_results}
\end{table}

\begin{figure}[ht!]
	\centering
	\includegraphics[width=\linewidth,height=0.42\textheight,keepaspectratio]{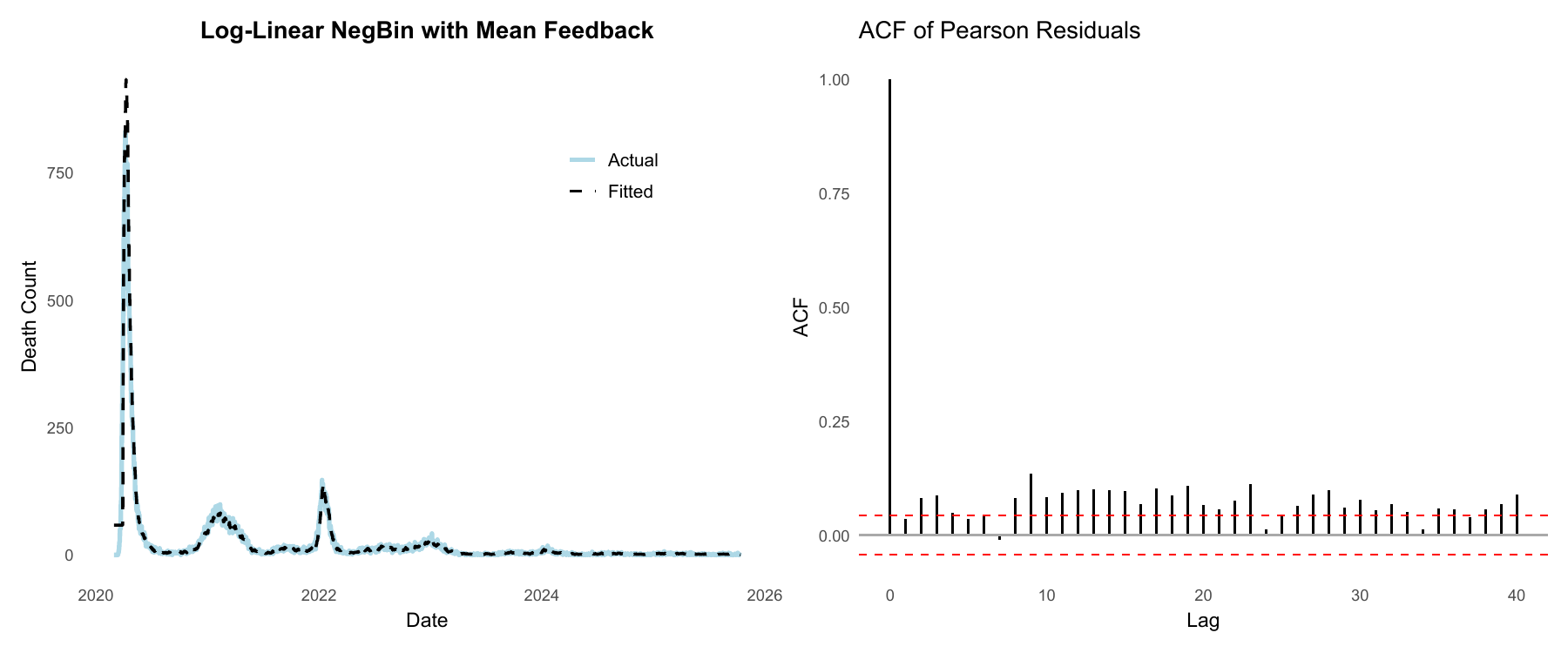}
	\caption{Fitted values and Pearson residual ACF for the log-linear negative binomial dHAR model.}
	\label{fig:plot7}
\end{figure}

We proceed with the negative binomial specification over the Poisson model because it accommodates the substantial overdispersion present in the count time series. Figure~\ref{fig:plot7} displays the fitted conditional mean trajectory from the log-linear negative binomial dHAR model overlaid on the observed daily COVID-19 mortality series (left) together with the sample ACF of the Pearson residuals (right). The fitted values closely track the observed mortality series across major outbreak waves, while the ACF of the Pearson residuals shows that the model captures the main temporal dynamics.

We benchmark the log-linear negative binomial dHAR against three standard models: $\text{INGARCH}(30,30)$ (including all lags from $1$ to $30$ in both past observations and feedback), the continuous $\text{HAR}$ model, and $\text{ARFIMA}$ (a continuous fractional-differencing long-memory model). Table~\ref{tab:model_performance} reports root mean squared error (RMSE), mean absolute error (MAE), and $R^2$ evaluated on the original scale of daily New York City COVID-19 death counts across the log-linear negative binomial dHAR model and the three benchmark specifications above. The dHAR model achieves the lowest MAE ($4.170$) and RMSE ($13.990$) alongside the highest $R^2$ ($0.965$), outperforming $\text{INGARCH}(30,30)$, $\text{HAR}$, and $\text{ARFIMA}$ on point accuracy.

In theory, $\text{INGARCH}(30,30)$ contains far more parameters than dHAR and might therefore be expected to match or surpass its in-sample fit. In practice, high-dimensional optimisation over $30$ observation lags and $30$ feedback lags can suffer from numerical instability, ill-conditioning, and sensitivity to starting values, with exact results potentially varying across \textsf{R} versions, package implementations, and hardware. More importantly, dHAR achieves strong and competitive accuracy with far fewer parameters, offering clearer parameter interpretation and more reliable standard errors than a heavily parameterised model.

\begin{table}[ht!]
	\centering
	\begin{tabular}{lrrr}
		\toprule
		Model & RMSE & MAE & $R^2$ \\
		\midrule
		INGARCH(30,30) & 19.860 & 8.040 & 0.929 \\
		ARFIMA         & 29.303 & 5.862 & 0.845 \\
		HAR            & 15.257 & 4.250 & 0.958 \\
		dHAR           & 13.990 & 4.170 & 0.965 \\
		\bottomrule
	\end{tabular}
\caption{Goodness-of-fit comparison (RMSE, MAE, and $R^2$) on the original scale of daily NYC COVID-19 death counts for dHAR and benchmark models.}
\label{tab:model_performance}
\end{table}

%Figure~\ref{fig:plot8} shows residual ACF and PACF diagnostics across models. While noticeable autocorrelation remains in the $\text{INGARCH}(30,30)$ and $\text{HAR}$ residuals, dHAR substantially reduces residual serial dependence, with most lags staying near or within the confidence bands.
%
%\begin{figure}[ht!]
%	\centering
%	\includegraphics[width=\textwidth]{Plot/Residual_ACF_PACF_Comparison.pdf}
%	\caption{Residual ACF and PACF diagnostics across competing models.}
%	\label{fig:plot8}
%	\vspace{2mm}
%	\begin{minipage}{0.95\textwidth}
%		\small\textit{Note:} ACF and PACF for INGARCH and dHAR are based on Pearson residuals. HAR residuals are standardized using sample mean and standard deviation, while ARFIMA residuals are evaluated on their original fitted scale.
%	\end{minipage}
%\end{figure}

\begin{figure}[ht!]
	\centering
	\includegraphics[width=\textwidth,height=0.42\textheight,keepaspectratio]{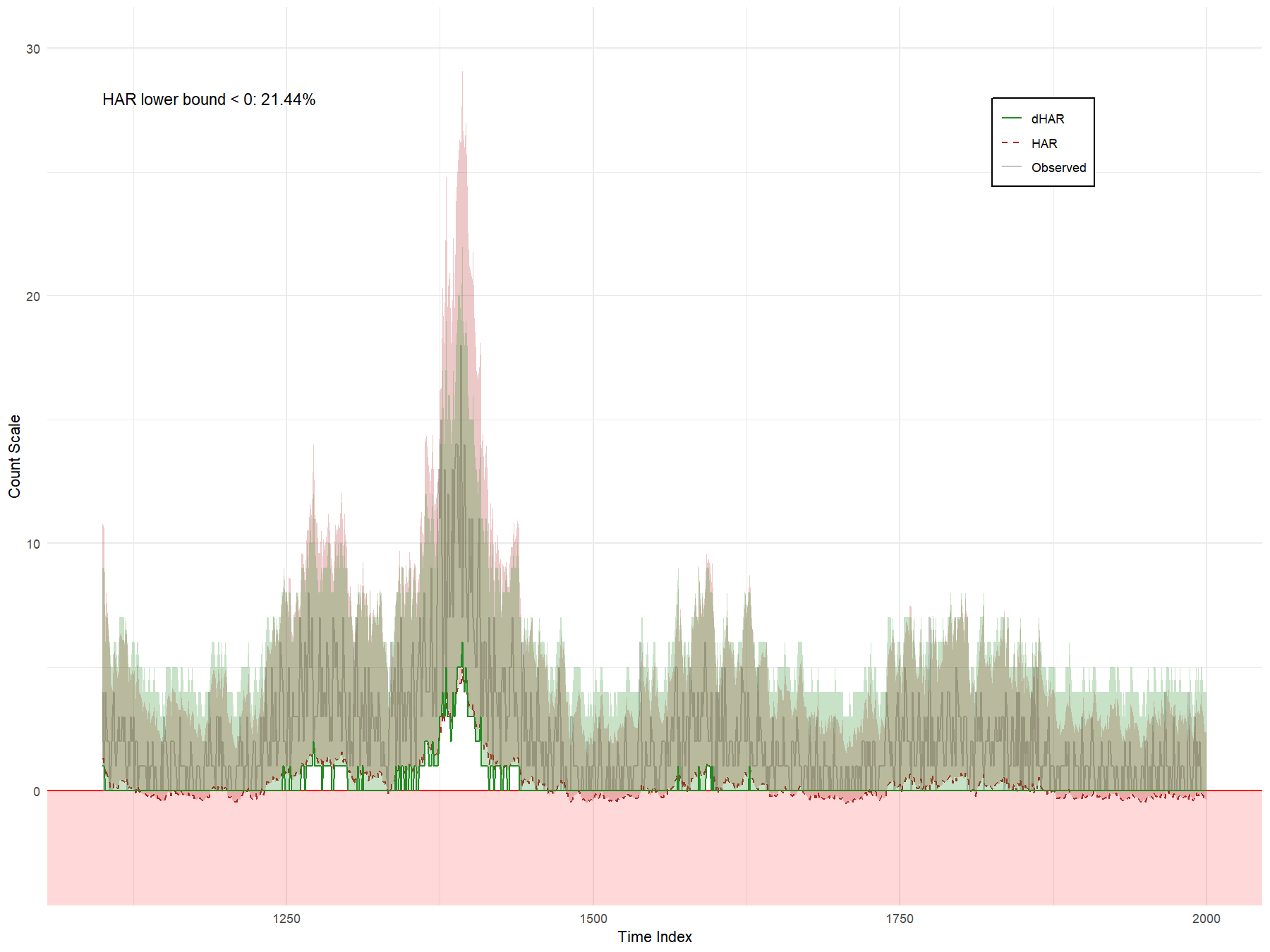}
	\caption{Time series comparison of $95\%$ prediction intervals for HAR and dHAR on NYC COVID-19 daily death counts, highlighting infeasible negative HAR lower bounds.}
	\label{fig:plot9}
\end{figure}

\begin{figure}[ht!]
	\centering
	\includegraphics[width=\textwidth,height=0.42\textheight,keepaspectratio]{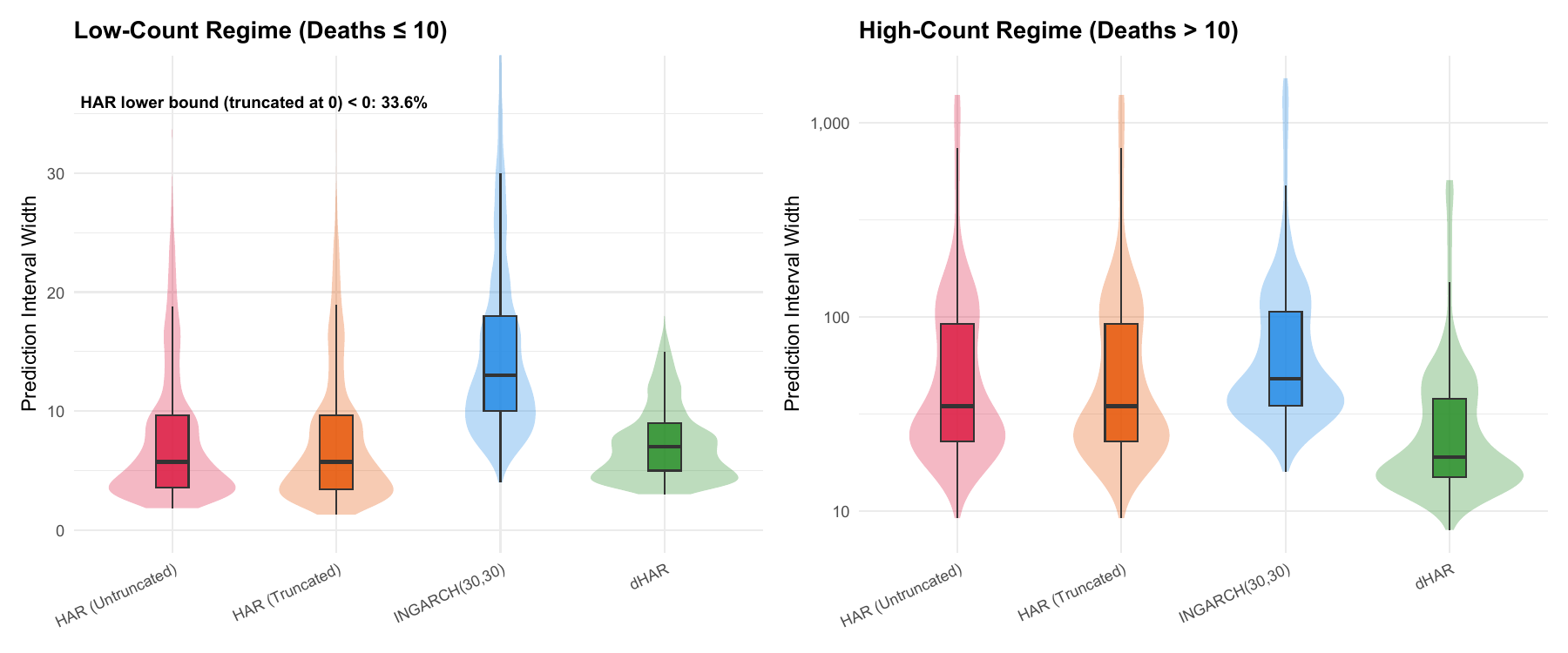}
	\caption{Distribution of $95\%$ prediction interval widths across low-count ($\le 10$ deaths) and high-count ($> 10$ deaths) regimes for HAR, INGARCH(30,30), and dHAR.}
	\label{fig:plot10}
\end{figure}

Figure~\ref{fig:plot9} tracks the $95\%$ prediction intervals of the continuous $\text{HAR}$ model and the discrete $\text{dHAR}$ model over the sample period, highlighting intervals that fall below zero, while Figure~\ref{fig:plot10} compares the distribution of $95\%$ prediction interval widths across low-count ($\le 10$ daily deaths) and high-count ($> 10$ daily deaths) regimes for $\text{HAR}$, $\text{INGARCH}(30,30)$, and $\text{dHAR}$.

As shown in Figure~\ref{fig:plot9}, continuous $\text{HAR}$ intervals frequently dip into negative territory during quieter mortality periods, affecting $21.44\%$ of lower bounds in the low-count regime, which is infeasible for non-negative count data. By contrast, $\text{dHAR}$ naturally enforces non-negative lower bounds across the entire trajectory. Turning to Figure~\ref{fig:plot10}, $\text{dHAR}$ keeps interval widths tightly controlled during low-count periods relative to $\text{INGARCH}(30,30)$, avoiding overly wide uncertainty bands when counts are small, and achieves narrower median interval widths than both $\text{HAR}$ and $\text{INGARCH}(30,30)$ during high-count outbreak periods. Together, these results demonstrate that $\text{dHAR}$ delivers both domain-consistent support and sharper interval precision across varying intensity regimes.

\subsection{Financial market activity: Boeing, Inc.}

We next examine daily trading volume for Boeing, Inc.\ (\textsf{BA}) from January~1, 2016, to December~31, 2024, retrieved from Yahoo Finance via the \texttt{quantmod} package; the sample size is $n=2263$. Because temporal aggregation preserves persistence, daily volume $V_t$ is scaled to a $5$-millisecond ($\Delta t = 0.005\text{s}$) average transaction intensity over a standard $6.5$-hour ($23{,}400$-second) trading session, yielding the discrete count series
\[
X_t = \left\lfloor \Delta t \cdot \frac{V_t}{23{,}400} \right\rfloor \in \mathbb{N}_0.
\]
This scaling strategy follows \cite{beran2025random}, who analyse trading volume for Microsoft and Netflix, and provides a practical way to study long-range dependence when intraday tick or high-frequency data are not publicly available: even though raw high-frequency records are typically restricted or costly to obtain, long-memory dynamics can still be detected from freely available aggregated series.

\begin{figure}[ht!]
	\centering
	\includegraphics[width=\textwidth]{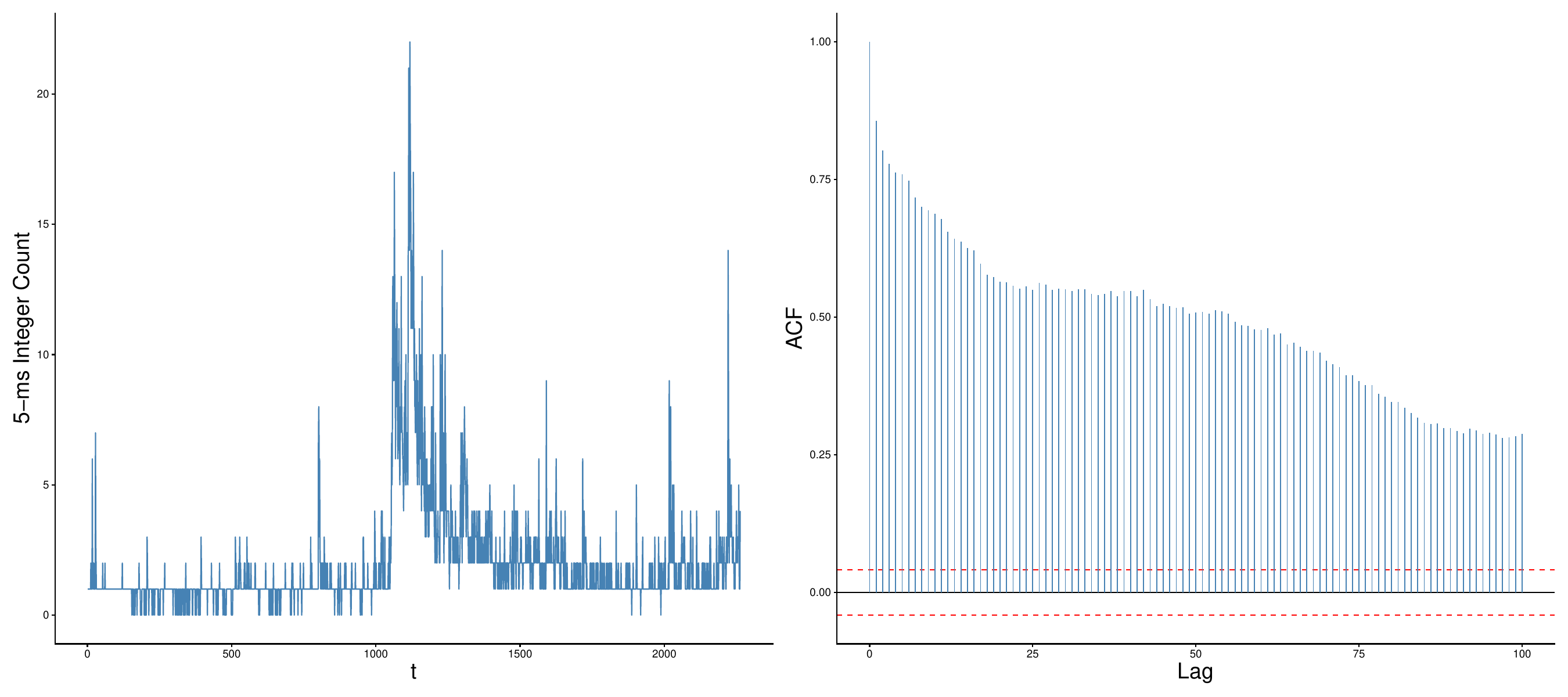}
	\caption{Daily scaled trading intensity counts (left) and sample ACF (right) for Boeing, Inc.\ (\textsf{BA}) from January~1, 2016, to December~31, 2024.}
	\label{fig:BA_ts}
\end{figure}

Figure~\ref{fig:BA_ts} shows the time series of Boeing (\textsf{BA}) daily scaled trading intensity counts (left) alongside its sample autocorrelation function (ACF) (right). The series exhibits persistent bursts of trading activity and volatility clustering, while the sample ACF decays slowly and remains positive across extended lags, consistent with long-range dependence in trading intensity.

Following an initial exploratory analysis, we find that the log-linear Poisson dHAR specification without feedback performs well among the candidate models. Table~\ref{tab:linear_model} reports the parameter estimates and standard errors for this specification. All lag coefficients are positive and statistically significant, with the daily component carrying the largest weight ($\widehat{\psi}_d = 0.726$), followed by the weekly ($\widehat{\psi}_w = 0.431$) and monthly ($\widehat{\psi}_m = 0.149$) components, reflecting a smooth decay in impact across trading horizons.

\begin{table}[ht!]
	\centering
	\begin{tabular}{lrr}
		\toprule
		\textbf{Parameter} & \textbf{Estimate} & \textbf{S.E.} \\
		\midrule
		$\alpha_0$ & $-$0.775 & 0.035 \\
		$\alpha_d$ &  0.726 & 0.049 \\
		$\alpha_w$ &  0.431 & 0.064 \\
		$\alpha_m$ &  0.149 & 0.052 \\
		\bottomrule
	\end{tabular}
\caption{Conditional maximum likelihood estimates and standard errors for the log-linear Poisson dHAR model without feedback on Boeing (\textsf{BA}) daily scaled trading intensity counts (January~1, 2016--December~31, 2024).}
\label{tab:linear_model}
\end{table}

\begin{figure}[ht!]
	\centering
	\includegraphics[width=\textwidth]{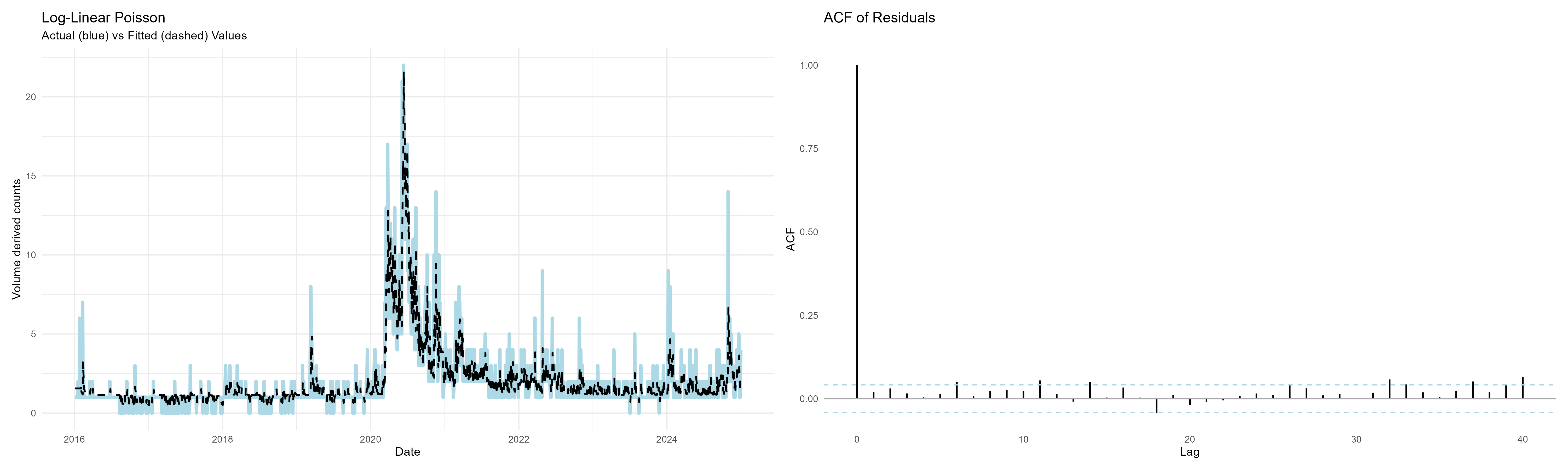}
	\caption{Fitted values and residual ACF for the log-linear Poisson dHAR model on Boeing data.}
	\label{fig:BA_diagnostics}
\end{figure}

Figure~\ref{fig:BA_diagnostics} shows that the fitted values track the main swings in trading intensity and that the residual ACF is largely contained within the significance bounds. Table~\ref{tab:model_comparison} compares model performance on the original count scale across $\text{INGARCH}(22,22)$, $\text{ARFIMA}$, $\text{HAR}$, and dHAR. The dHAR model achieves the lowest RMSE ($1.0928$) and highest $R^2$ ($0.7626$), while maintaining MAE ($0.6024$) competitive with $\text{HAR}$ ($0.5821$) and $\text{ARFIMA}$ ($0.5824$).

\begin{table}[ht!]
	\centering
	\begin{tabular}{lrrr}
		\toprule
		Model & RMSE & MAE & $R^2$ \\
		\midrule
		INGARCH(22,22) & 1.2197 & 0.7425 & 0.7042 \\
		ARFIMA         & 1.1308 & 0.5824 & 0.7458 \\
		HAR            & 1.1299 & 0.5821 & 0.7462 \\
		dHAR           & 1.0928 & 0.6024 & 0.7626 \\
		\bottomrule
	\end{tabular}
\caption{Goodness-of-fit comparison (RMSE, MAE, and $R^2$) on the original count scale of Boeing (\textsf{BA}) daily scaled trading intensity for dHAR and benchmark models.}\label{tab:model_comparison}
\end{table}

\begin{figure}[ht!]
	\centering
	\includegraphics[width=0.9\textwidth]{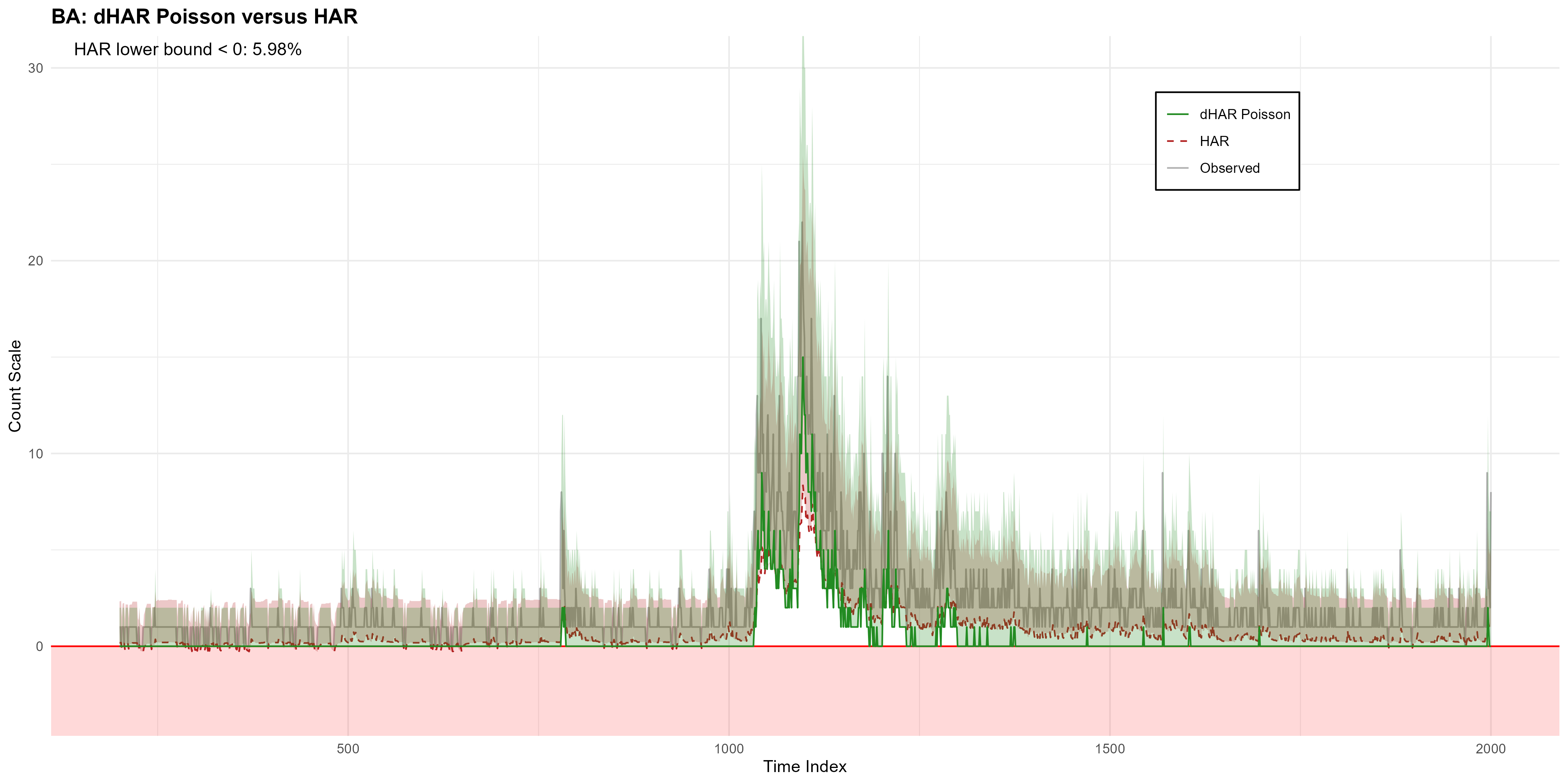}
	\caption{Comparison of $95\%$ prediction intervals for log-linear Poisson dHAR and continuous HAR on Boeing (\textsf{BA}) daily scaled trading intensity counts, highlighting infeasible negative HAR lower bounds.}
	\label{fig:BA_zero}
\end{figure}

Finally, Figure~\ref{fig:BA_zero} illustrates the $95\%$ prediction intervals for the continuous $\text{HAR}$ model and the log-linear Poisson $\text{dHAR}$ specification on Boeing (\textsf{BA}) daily scaled trading intensity counts. While the continuous $\text{HAR}$ intervals occasionally dip below zero, affecting $5.98\%$ of lower bounds in the displayed window, which is infeasible for non-negative counts, $\text{dHAR}$ preserves strictly non-negative bounds and adjusts interval widths across low- and high-intensity trading regimes.

%\begin{figure}[ht!]
%	\centering
%	\includegraphics[width=\textwidth]{Plot/BA_Compare.png}
%	\caption{$95\%$ prediction interval widths across models in low- and high-count regimes for Boeing data.}
%	\label{fig:BA_comparison}
%\end{figure}
			
\section{Conclusion}\label{sec:conclusion}

This paper introduces linear and log-linear discrete Heterogeneous AutoRegressive (dHAR) models for persistent count time series under conditional Poisson and Negative Binomial distributions. By aggregating past observations and conditional means across short-, medium-, and long-term horizons, the proposed framework approximates long-range dependence parsimoniously without relying on fractional differencing or intricate latent structures. We establish sufficient conditions for stationarity and ergodicity, derive score and information quantities for conditional maximum likelihood estimation, and evaluate finite-sample estimator properties alongside Hessian-based and parametric bootstrap standard errors via Monte Carlo simulations. In particular, the log-linear formulation avoids boundary parameter constraints, improves numerical stability, and offers greater modelling flexibility. Empirical applications to daily New York City COVID-19 mortality counts and scaled daily trading intensity counts for Boeing, Inc.\ confirm that the dHAR framework captures multi-horizon persistence, preserves non-negative count support, and compares favourably against standard benchmarks. Future work could explore multivariate extensions, exogenous covariates, or alternative count distributions such as zero-inflated or generalised specifications.

\vspace{.5cm}

\medskip
\noindent\textbf{Funding.} Keerthi Venkatesh's doctoral studies are funded by the School of Mathematics and Statistics, University College Dublin, through the Research Demonstratorship scheme.

\medskip
\noindent\textbf{Conflicts of interest.} None declared.

\medskip
\noindent\textbf{Data availability.} The COVID-19 mortality data are publicly available from New York City's official public health surveillance system. The daily trading volume data for Boeing, Inc.\ (BA) from January~1, 2016, to December~31, 2024, are publicly accessible via Yahoo Finance (and retrievable, for instance, using the \texttt{quantmod} package in \textsf{R}).

%\noindent\textbf{Data availability and code.} The COVID-19 mortality data are publicly available from New York City's official public health surveillance system. The daily trading volume data for Boeing, Inc.\ (BA) from January~1, 2016, to December~31, 2024, are publicly accessible via Yahoo Finance (and retrievable, for instance, using the \texttt{quantmod} package in \textsf{R}). The code to replicate the empirical illustrations is provided in the Supplementary Material. Minor numerical differences may occur across computing environments due to differences in \textsf{R} versions, package versions, or hardware architectures.

\end{document}